\documentclass[11pt,a4paper]{article}

\usepackage[utf8]{inputenc}
\usepackage[T1]{fontenc}
\usepackage[english]{babel}
\usepackage[margin=2.5cm]{geometry}
\usepackage{lmodern}
\usepackage{amsmath,amssymb,mathtools}
\usepackage{graphicx}
\usepackage{booktabs,threeparttable,tabularx}
\usepackage{subcaption}
\usepackage{placeins}
\usepackage{xcolor}
\usepackage{microtype}
\usepackage{authblk}
\usepackage{setspace}
\usepackage{lineno}
\usepackage[round,authoryear]{natbib}
\usepackage{xurl}
\usepackage{hyperref}

\hypersetup{
    colorlinks=true,
    linkcolor=blue!60!black,
    citecolor=blue!60!black,
    urlcolor=blue!60!black,
    pdftitle={Feasibility of GRASE-Based Myelin Water Imaging at 0.55 T},
    pdfauthor={Erick J. Canales-Rodriguez et al.}
}

\newcommand{\MWF}{\ensuremath{\mathrm{MWF}}}

\title{\textbf{Feasibility of GRASE-Based Myelin Water Imaging at 0.55 T: Effects of Acceleration, Reconstruction, and Denoising}}

\author[1,2,3,*]{Erick J. Canales-Rodr\'{i}guez}
\author[4,5,6]{Thomas Yu}
\author[4,5,6]{Jocelyn Philippe}
\author[7]{Dominik Nickel}
\author[1,2,3]{Juan Manuel G\'{o}rriz}
\author[7]{Tobias Kober}
\author[4,5,6]{Tom Hilbert}
\author[4]{Gian Franco Piredda}

\affil[1]{Department of Signal Theory, Networking and Communications, University of Granada, Granada, Spain}

\affil[2]{Research Centre for Information and Communication Technologies (CITIC), University of Granada, Granada, Spain}

\affil[3]{Andalusian Research Institute in Data Science and Computational Intelligence (DaSCI), Granada, Spain}

\affil[4]{Swiss Innovation Hub, Siemens Healthineers International AG, Lausanne, Switzerland}

\affil[5]{Department of Radiology, Lausanne University Hospital and University of Lausanne, Lausanne, Switzerland}

\affil[6]{LTS5, Ecole Polytechnique F\'{e}d\'{e}rale de Lausanne (EPFL), Lausanne, Switzerland}

\affil[7]{Research \& Clinical Translation, Magnetic Resonance, Siemens Healthineers AG, Erlangen, Germany}

\affil[*]{Correspondence: \href{mailto:ejcanalesr@ugr.es}{ejcanalesr@ugr.es}}

\date{}

\begin{document}

\maketitle

\begin{abstract}
Low-field MRI could broaden access to quantitative neuroimaging. We investigated the feasibility of myelin water imaging (MWI) at 0.55 T using 3D multi-echo gradient and spin echo (GRASE) and examined how acquisition acceleration, image reconstruction, and denoising influence myelin water fraction (MWF) estimates. Four healthy volunteers underwent imaging at 2.5 mm isotropic resolution with two parallel imaging schemes: GRAPPA $\times2$ (13:17 min) and GRAPPA $2\times2$ (6:41 min). The more accelerated data were reconstructed conventionally and with deep learning (DL). Three non-negative spectral estimators (NNLS, BayesReg, and ARUMBA) were applied with and without local principal component analysis denoising. MWF agreement was assessed across and within 20 white matter tracts, and sensitivity to the upper $T_2$ limit used to quantify myelin water was examined. The 13-min acquisition yielded anatomically informative MWF and complementary relaxation parameter maps with conventional reconstruction and denoising. Higher acceleration substantially degraded local MWF map quality with conventional reconstruction, although tract-averaged MWF values remained relatively consistent. DL improved voxelwise agreement with the less accelerated acquisition for all estimators. Denoising reduced mean MWF and improved both voxelwise metrics in all six comparisons, whereas regional RMSE decreased in only two and regional correlation decreased in all six. NNLS was least sensitive to the myelin-water $T_2$ cutoff, whereas BayesReg was most sensitive near the intermediate-$T_2$ lobe. These findings support the feasibility of GRASE-based MWI at 0.55 T and highlight the importance of evaluating map quality, not only regional averages, when selecting faster acquisition and processing strategies.

\end{abstract}

\noindent\textbf{Keywords:}
low-field MRI, myelin water fraction, multi-echo GRASE, deep learning reconstruction, denoising, multicomponent relaxometry

\section{Introduction}
Magnetic resonance imaging (MRI) provides a window into the living brain, from its macroscopic anatomy to the microstructural properties of its constituent tissues. Access to these measurements, however, varies widely across health systems. The purchase and installation of a scanner, together with the infrastructure, energy and maintenance required over its lifetime, pose substantial barriers in many regions. Modern low-field MRI systems offer an opportunity to extend the use of MRI to smaller hospitals and communities where conventional high-field systems may be difficult to sustain \citep{Marques2019,Arnold2023}. An economic assessment of modern 0.55 T systems compared with 1.5 T systems estimated savings of approximately 40--50\% in purchase price and 45\% in maintenance costs for comparable service contracts, with additional installation savings depending on the site \citep{Vosshenrich2022}. Establishing which quantitative MRI techniques can be implemented at low field within practical acquisition times is therefore an important step toward extending the benefits of advanced neuroimaging to a wider population.

Myelin water imaging (MWI) is a particularly attractive technique in this context. Myelin facilitates efficient neural transmission and undergoes changes throughout development, aging and disease. MWI uses differences in transverse relaxation times ($T_2$) among water populations to estimate the fraction of MR-visible water signal associated with water confined between the myelin bilayers \citep{MacKay1994,Whittall1997,AlonsoOrtiz2015,Lee2021,Piredda2021Review,Piredda2022}. The resulting myelin water fraction (MWF) is related to tissue myelin content, as supported by histological investigations \citep{Laule2006,Laule2008,Laule2018}. MWI and multicomponent $T_2$ relaxometry have been used to investigate microstructural alterations in multiple sclerosis \citep{Laule2010,Balaji2022}, schizophrenia \citep{Flynn2003}, Parkinson's disease \citep{Dean2016}, mild cognitive impairment and dementia \citep{Bouhrara2018}, and subjective cognitive decline \citep{Rivas2025}, as well as age- and sex-related differences in brain microstructure \citep{CanalesAge2021}. Extending MWI to more affordable scanners could facilitate studies of these processes in populations and clinical environments that are currently underrepresented in quantitative neuroimaging research.

In multi-echo spin-echo-based MWI, images acquired at multiple echo times are used to estimate the distribution of $T_2$ values in each voxel. In white matter (WM), the short-$T_2$ component is commonly associated with myelin water, while the dominant intermediate-$T_2$ component is attributed mainly to intra- and extracellular water. Longer-$T_2$ contributions may arise from relatively unrestricted water, including cerebrospinal fluid. MWF is calculated as the fraction of the total spectral amplitude below a chosen upper limit for myelin-water $T_2$, hereafter referred to as the myelin-water $T_2$ cutoff. Reliable quantification of this fraction requires distinguishing the short-$T_2$ contribution from the other spectral components. Separating relaxation components from a finite set of noisy measurements is, however, an ill-conditioned inverse problem because components with similar $T_2$ values produce very similar signal decays. This makes the estimation particularly challenging for myelin water, which represents a small fraction of the total signal and decays rapidly. A common approach is to represent the $T_2$ distribution on a predefined grid of relaxation times and estimate the corresponding non-negative amplitudes. Previous work has investigated different regularization strategies for non-negative spectral estimation and their effects on the recovered distributions and MWF \citep{Whittall1989,Wiggermann2020,CanalesComparison2021,CanalesBayes2021}. Studies of multi-echo relaxometry across scanners and sessions have further illustrated the importance of acquisition and processing choices for quantitative measurements \citep{Meyers2013,Fischi2022}.

The prospects for MWI at low field depend on two competing factors: a lower signal-to-noise ratio (SNR) makes it more difficult to resolve individual relaxation components, whereas greater relative separation of their relaxation rates can facilitate their estimation \citep{Istratov1999,Graham1996}. While the molecular contribution to $T_2$ relaxation is expected to depend relatively weakly on field strength, susceptibility-induced field variations and the associated diffusion-mediated dephasing are reduced at low field \citep{Marques2019,Schaeper2024}. Longer apparent $T_2$ values could therefore help preserve signal at later echoes. If the intra- and extracellular water component experiences a greater relative increase in $T_2$ than the myelin water component, the ratio of their relaxation times would increase, potentially facilitating their separation. Greater transmit radiofrequency field ($B_1^+$) homogeneity at low field may also reduce spatial variations in the effective refocusing flip angle and stimulated-echo contributions. A previous investigation of MWI at 0.55 T used a 3D multi-gradient-echo acquisition and decomposition of the $T_2^*$ signal \citep{Schaeper2024}. The feasibility of spin-echo-based MWI at 0.55 T and the effects of accelerated sampling and image processing on MWF remain to be established.

Acquisition and reconstruction techniques developed at higher field strengths could help address the SNR and acquisition time constraints of low-field MRI. Parallel imaging, which reduces the number of phase-encoding steps by exploiting spatial information encoded by receiver coils \citep{Griswold2002}, is one such approach. Its combination with multi-echo gradient and spin echo (GRASE) has enabled whole-brain MWI at high spatial resolution within approximately ten minutes at high field strengths \citep{PireddaGRASE2021}. More recently, deep learning (DL) approaches that combine measured k-space data with learned image priors have improved the quality of accelerated MRI acquisitions \citep{Hammernik2018,Bathla2024}. Image denoising provides a complementary approach by exploiting redundancy across multiple contrasts. In particular, principal component analysis (PCA) has been shown to improve the precision of parameters derived from multicomponent $T_2$ relaxometry \citep{Does2019}, motivating an evaluation of PCA-based denoising at low field.

In this proof-of-concept study, we investigate the feasibility of MWI at 0.55 T using a 3D multi-echo GRASE sequence adapted from our previous high-field implementation \citep{PireddaGRASE2021}. We evaluate two parallel imaging schemes, conventional and DL reconstruction of the more accelerated acquisition, and local PCA denoising \citep{Manjon2013}. Moreover, three non-negative spectral estimation methods are used to examine the dependence of MWF on the processing strategy and the myelin-water $T_2$ cutoff. The estimated MWF images are compared at the regional and voxelwise levels to characterize the trade-off between acquisition time and spatial map quality.

\section{Materials and methods}

\subsection{Participants and MRI acquisitions}
Four healthy volunteers (one female; age range: 23--39 years) underwent brain MRI on a 0.55 T scanner (MAGNETOM Free.Max, Siemens Healthineers, Forchheim, Germany) using a 12-channel head coil. Written informed consent was obtained before each examination, in agreement with local institutional regulations. A research 3D multi-echo GRASE sequence \citep{PireddaGRASE2021} was acquired twice using different parallel imaging schemes. Both acquisitions provided 32 echoes with an echo spacing of 12.32 ms and 54 transverse slices at 2.5 mm isotropic resolution. The acquisitions used GRAPPA acceleration of $\times2$ and $2\times2$, with scan times of 13:17 and 6:41 min, respectively. A high-resolution magnetization-prepared rapid gradient-echo (MPRAGE) image was additionally acquired for anatomical reference. The protocol parameters are summarized in Table~\ref{tab:protocol}. \begin{table}[htbp]
\centering\small\singlespacing
\caption{MRI acquisition parameters at 0.55 T. D2 and D3 use the same acquired data. The GRASE flip angle is the nominal refocusing angle.}\label{tab:protocol}
\begin{tabular}{@{}lccc@{}}
\toprule
Parameter & GRASE (D1) & GRASE (D2/D3) & MPRAGE\\
\midrule
Resolution (mm$^3$) & $2.5\times2.5\times2.5$ & $2.5\times2.5\times2.5$ & $1.2\times1.2\times1.2$\\
Slices & 54 & 54 & 160\\
Orientation & Transverse & Transverse & Sagittal\\
FOV (mm$^3$) & $230\times230\times135$ & $230\times230\times135$ & $268\times268\times192$\\
TI (ms) & -- & -- & 832\\
Echo spacing (ms) & 12.32 & 12.32 & --\\
Number of echoes & 32 & 32 & --\\
Flip angle ($^\circ$) & 180 & 180 & 20\\
TR (ms) & 1000 & 1000 & 1700\\
Undersampling & GRAPPA $\times2$ & GRAPPA $2\times2$ & GRAPPA $\times2$\\
Acquisition time (min:s) & 13:17 & 6:41 & 3:17\\
\bottomrule
\end{tabular}
\end{table}

\subsection{Image reconstruction and denoising}
The less accelerated acquisition was reconstructed using conventional GRAPPA ($\mathrm{D1}$). The more accelerated acquisition was reconstructed using conventional GRAPPA ($\mathrm{D2}$) and a 3D DL-based method ($\mathrm{D3}$). D2 and D3 thus share the same acquired k-space data. The DL reconstruction was performed directly on the scanner. The approach, based on the principles of variational networks \citep{Hammernik2018,Bathla2024}, combines undersampled k-space data and coil sensitivity information through six iterations of data-consistency operations and learned image updates. The network was implemented in PyTorch and trained on 5,000 pairs derived from fully sampled 3D data acquired in healthy volunteers at 1.5 and 3 T.

Each of the three reconstructed datasets was analyzed both before and after denoising using local PCA \citep{Manjon2013}, as implemented in DIPY \citep{Garyfallidis2014}. Denoising was applied jointly across echoes using $5\times5\times5$-voxel spatial patches. A noise standard-deviation map was estimated using \texttt{pca\_noise\_estimate} with bias correction disabled and Gaussian smoothing (\texttt{smooth=3}). We used \texttt{tau\_factor=1}, setting the PCA eigenvalue threshold to the estimated local noise variance, as in previous work \citep{CanalesBB2026}. This yielded six datasets per subject.

\subsection{\texorpdfstring{$T_2$}{T2} spectral estimation and MWF quantification}
The multi-echo signal in each voxel was modeled as a non-negative linear combination of dictionary signals evaluated at 60 logarithmically spaced $T_2$ values between 10 and 2000 ms. The dictionary was generated using the extended phase graph (EPG) formalism to account for stimulated echoes associated with imperfect refocusing pulses \citep{Prasloski2012}. Conditional on the effective refocusing angle, the measured signal is modeled as

\begin{equation}
\mathbf y=\mathbf A\mathbf x+\boldsymbol\varepsilon,
\label{eq:signal}
\end{equation}

where $\mathbf y\in\mathbb R^{32}$ contains the measured echo amplitudes, $\mathbf A\in\mathbb R^{32\times60}$ is the dictionary, $\mathbf x\in\mathbb R_+^{60}$ is the discrete $T_2$ spectrum (the non-negative amplitude associated with each grid point), and $\boldsymbol\varepsilon$ represents the measurement error. Dictionaries were precomputed for refocusing angles from $90^\circ$ to $180^\circ$ at approximately $0.33^\circ$ intervals. The effective refocusing angle was estimated voxelwise using a previously described procedure \citep{CanalesComparison2021,CanalesBayes2021}, and the dictionary corresponding to the closest precomputed angle was selected.

Three estimators were selected to represent different approaches to the inverse problem. NNLS and BayesReg use a least-squares data-fidelity term, corresponding to an additive, independent Gaussian noise model with constant variance. The non-negative least-squares (NNLS) and Bayesian regularized NNLS (BayesReg) estimators were implemented using the multicomponent relaxometry toolbox \citep{CanalesComparison2021,CanalesBayes2021}, available at \url{https://github.com/ejcanalesr/multicomponent-T2-toolbox}. Conventional NNLS estimates the weights by minimizing the squared residual,

\begin{equation}
\hat{\mathbf x}_{\mathrm{NNLS}}\in\arg\min_{\mathbf x\geq0}\|\mathbf y-\mathbf A\mathbf x\|_2^2.
\end{equation}

The NNLS problem was solved using the active-set algorithm \citep{LawsonHanson1974}. BayesReg introduces an energy penalty that accounts for the nonuniform $T_2$ discretization \citep{CanalesBayes2021},

\begin{equation}
\hat{\mathbf x}_{\mathrm{BR}}=\arg\min_{\mathbf x\geq0}\left\{\|\mathbf y-\mathbf A\mathbf x\|_2^2+\lambda\|\mathbf D^{-1}\mathbf x\|_2^2\right\},
\end{equation}

where $\mathbf D$ is the diagonal matrix of bin widths and $\lambda$ is automatically selected for each voxel using a previously described Bayesian procedure \citep{CanalesBayes2021}. Weighting the spectral amplitudes by the inverse bin widths accounts for the nonuniform spacing of the relaxation times.

The third estimator was adapted from the accelerated RUMBA-SD (ARUMBA) algorithm, previously evaluated for non-negative spherical deconvolution \citep{CanalesSparse2019}. It uses multiplicative updates based on a Rician magnitude-noise model, with Nesterov acceleration and adaptive restart \citep{Nesterov2004,ODonoghue2015}. Each voxel was initialized with the mean NNLS spectrum across all voxels, rescaled to match its total NNLS amplitude. The noise variance was updated during optimization. We performed 1000 iterations, which was sufficient for practical convergence in the data analyzed. Like NNLS, ARUMBA does not impose an explicit penalty on the shape of the spectrum.

The estimated $T_2$ spectrum was partitioned into three ranges associated with myelin water (MW), intra- and extracellular water (IE), and quasi-free water (QF) \citep{MacKayLaule2016,Meyers2013}. The corresponding sets of spectral-bin indices were defined as:

\begin{equation}
\begin{aligned}
\mathcal I_{\mathrm{MW}}=\{j:T_{2,j}\leq\tau\}, \\
\mathcal I_{\mathrm{IE}}=\{j:\tau<T_{2,j}\leq t_c\},\\ 
\mathcal I_{\mathrm{QF}}=\{j:T_{2,j}>t_c\},
\end{aligned}
\label{eq:ranges}
\end{equation}

where $\tau$ is the myelin-water $T_2$ cutoff and $t_c=200$ ms separates the intermediate- and long-$T_2$ ranges. The sum of the spectral amplitudes was denoted by $W=\sum_{j=1}^{60}\hat x_j$. The myelin water fraction (MWF), intra- and extracellular water fraction (IEWF) and quasi-free water fraction (QFWF) were calculated as:

\begin{equation}
\begin{aligned}
\MWF(\tau)=\frac{\sum_{j\in\mathcal I_{\mathrm{MW}}}\hat x_j}{W}, \\
\mathrm{IEWF}=\frac{\sum_{j\in\mathcal I_{\mathrm{IE}}}\hat x_j}{W}, \\
\mathrm{QFWF}=\frac{\sum_{j\in\mathcal I_{\mathrm{QF}}}\hat x_j}{W}.
\end{aligned}
\label{eq:mwf}
\end{equation}

Following the definition of the geometric mean relaxation time \citep{Bjarnason2011}, we computed the geometric mean $T_2$ of the intra- and extracellular water component as
\begin{equation}
T_2^{\mathrm{IE}}=\exp\left(\frac{\sum_{j\in\mathcal I_{\mathrm{IE}}}\hat x_j\log T_{2,j}}{\sum_{j\in\mathcal I_{\mathrm{IE}}}\hat x_j}\right).
\end{equation}

We used a common myelin-water $T_2$ cutoff of $\tau=45$ ms, slightly higher than the 40 ms cutoff commonly used at 3 T \citep{Meyers2013,MacKayLaule2016,CanalesComparison2021} and selected from the transition region in the mean spectra. The quantitative evaluation in this study focuses on MWF. The sensitivity of MWF to this cutoff was examined as described in Section~\ref{sec:spectral}.

\subsection{Spatial normalization and anatomical regions}
\label{sec:registration}

The computed MWF maps were spatially normalized to the JHU-ICBM atlas space \citep{Hua2008,Jenkinson2012}. To estimate the spatial transformations, we used the 3D GRASE volumes corresponding to the 13th echo time, selected for their contrast similarity to the JHU-ICBM $T_2$ template. The D1 and D3 volumes served as registration references for the two acquisitions. The reference volumes were brain-masked and corrected for intensity inhomogeneity with N4 \citep{Tustison2010}. An intra-subject template was constructed from the two reference images using rigid registration in ANTs, followed by explicit rigid alignment of each reference to the final template. The intra-subject template was then registered to the JHU-ICBM $T_2$ template using rigid, affine, and symmetric diffeomorphic transformations \citep{Avants2008}. The composed transformations were applied to the MWF maps using a single linear interpolation step, with an output resolution of 1 mm isotropic, matching the JHU-ICBM white-matter tractography maximum-probability atlas (\texttt{thr0}) distributed with FSL \citep{Jenkinson2012}, which comprises 20 WM tracts \citep{Hua2008}. Brain masks were resampled using nearest-neighbor interpolation. Maps and masks derived from the same acquisition shared the same spatial transformation. For each subject, the intersection of the registered brain masks was used for all comparisons.

\subsection{Spectral analysis and cutoff sensitivity}
\label{sec:spectral}

To examine the shape of the estimated spectra in WM, the JHU-ICBM tract labels were transformed into the native image space of each acquisition using the inverse composed registration and nearest-neighbor interpolation. For each acquisition, the WM mask comprised the union of the 20 transformed tract labels intersected with the common brain mask in native space. Each voxel's spectrum was normalized by its total amplitude. The mean spectrum was calculated by averaging the normalized spectra within each subject and then across subjects for each estimator and dataset.

Cutoff sensitivity was assessed by calculating MWF from each subject's mean spectrum for myelin-water $T_2$ cutoffs between 35 and 55 ms. The relative change from the MWF obtained at 45 ms was calculated as

\begin{equation}
\Delta_s(\tau)=100\,\frac{\MWF_s(\tau)-\MWF_s(45\,\mathrm{ms})}{\MWF_s(45\,\mathrm{ms})}.
\end{equation}

The mean and standard deviation (SD) of these relative changes across subjects were used to summarize cutoff sensitivity.

\subsection{Regional and voxelwise agreement}

The less accelerated acquisition (D1) served as the reference for comparing D2 and D3. Comparisons were performed separately for each spectral estimator, using either the original or the denoised datasets for both acquisitions. Agreement was assessed at two spatial scales.

For a given subject and tract $r$, let $x_{r,v}$ and $y_{r,v}$ denote the MWF values at matching voxel $v$ in the reference and compared datasets, respectively. We define the voxelwise difference and the difference between the two tract means as

\begin{equation}
d_{r,v}=y_{r,v}-x_{r,v},\quad
\bar d_r=\bar y_r-\bar x_r=\frac{1}{n_r}\sum_{v=1}^{n_r}d_{r,v},
\label{eq:diffs}
\end{equation}

where $n_r$ is the number of voxels in tract $r$ and $\bar x_r$ and $\bar y_r$ are the respective tract means.

\textit{Regional analysis}: Mean MWF was calculated within each WM tract of the JHU-ICBM atlas. For each subject, the regional RMSE was calculated across the $R=20$ tract means as

\begin{equation}
\mathrm{RMSE}_{\mathrm{ROI}}=\sqrt{\frac{1}{R}\sum_{r=1}^R\bar d_r^{\,2}}.
\label{eq:rmse_roi}
\end{equation}

The signed mean (bias) and SD of the regional differences, Pearson correlation, and the slope of a linear regression between the paired tract means were also calculated. These metrics characterize the agreement of regional MWF values across tracts. Bland--Altman plots \citep{BlandAltman1986} were generated by pooling the paired tract means across subjects; the mean difference and descriptive limits of agreement (mean difference $\pm1.96$ SD) summarize the pooled regional differences.

\textit{Voxelwise analysis}: For each subject and tract, the voxelwise RMSE was calculated as

\begin{equation}
\mathrm{RMSE}_{r,\mathrm{vox}}=\sqrt{\frac{1}{n_r}\sum_{v=1}^{n_r}d_{r,v}^2}.
\label{eq:rmse_vox}
\end{equation}

Notice that the squared voxelwise RMSE within a tract can be decomposed as

\begin{equation}
\mathrm{RMSE}_{r,\mathrm{vox}}^2=\bar d_r^{\,2}+\frac{1}{n_r}\sum_{v=1}^{n_r}(d_{r,v}-\bar d_r)^2.
\label{eq:decomposition}
\end{equation}

The first term is the squared difference between tract means and the second is the variance of the voxelwise differences within that tract. Pearson correlation was also calculated between the two vectors of MWF values within each tract. The subject-level voxelwise RMSE and correlation were calculated as

\begin{equation}
\mathrm{RMSE}_{\mathrm{vox}}=\frac{1}{R}\sum_{r=1}^R\mathrm{RMSE}_{r,\mathrm{vox}},\quad
\rho_{\mathrm{vox}}=\frac{1}{R}\sum_{r=1}^R\rho_r,
\label{eq:aggregate_vox}
\end{equation}

where $\rho_r$ is the within-tract Pearson correlation. Both metrics give equal weight to each tract. Thus, the regional $\mathrm{RMSE}_{\mathrm{ROI}}$ is the root-mean-square of tract-mean differences, whereas the voxelwise $\mathrm{RMSE}_{\mathrm{vox}}$ metric is the arithmetic mean of within-tract RMSE values. This analysis measures agreement of the local MWF values within tracts, complementing the comparison of tract averages.

For both analyses, subject-level metrics were summarized by their mean and SD across subjects. In addition to the D1--D2 and D1--D3 comparisons, a direct D2--D3 comparison was performed to characterize the effect of DL reconstruction on the same accelerated acquisition.

\section{Results}

\subsection{Maps of spectrum-derived parameters}

\begin{figure}[!htbp]
\singlespacing
\centering
\includegraphics[width=0.6\textwidth]{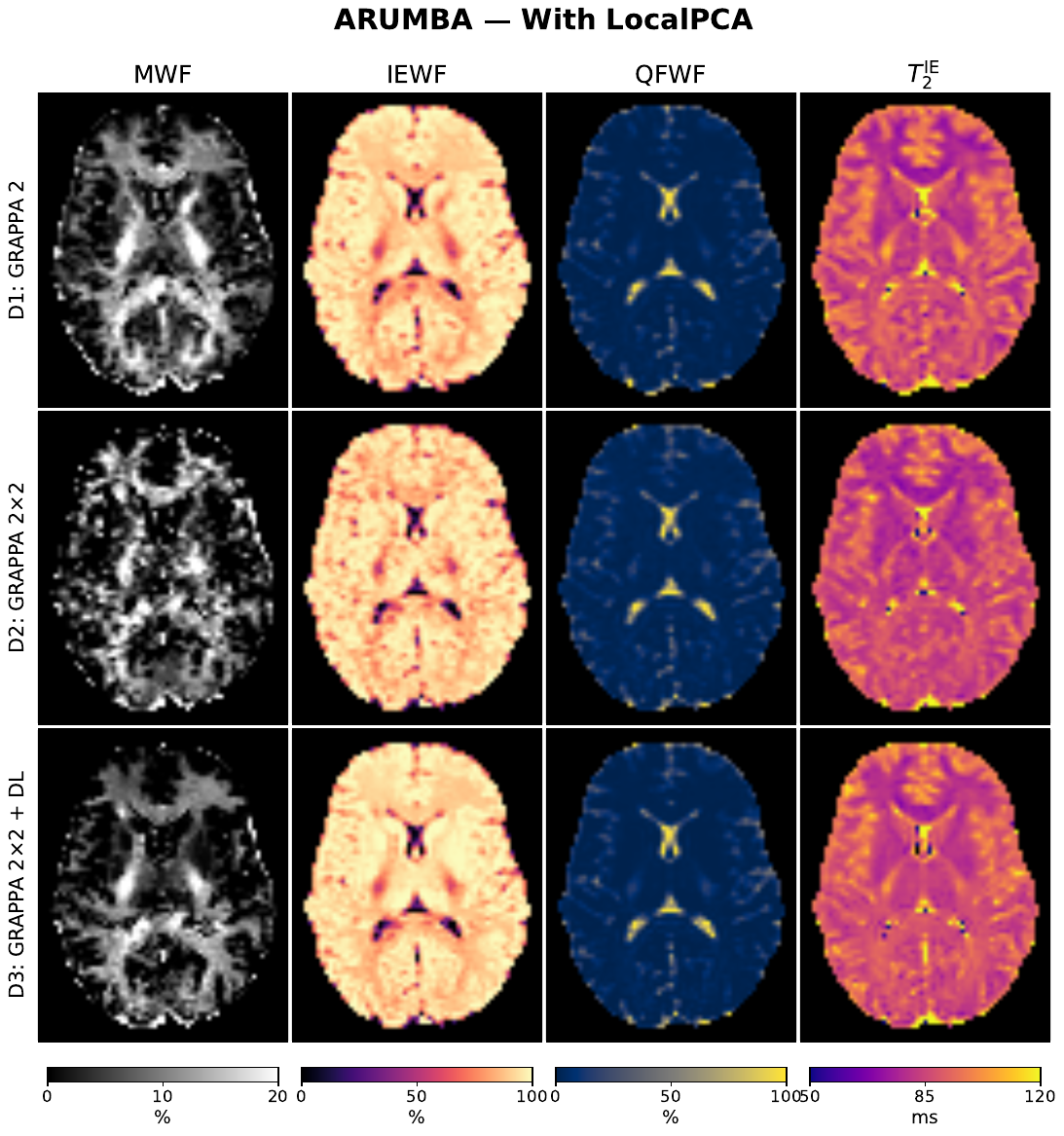}
\caption{Representative axial maps of myelin water fraction (MWF), intra- and extracellular water fraction (IEWF), quasi-free water fraction (QFWF) and geometric mean $T_2$ of intra- and extracellular water ($T_2^{\mathrm{IE}}$), obtained with ARUMBA after local PCA denoising. Rows show D1, conventional GRAPPA $\times2$; D2, conventional GRAPPA $2\times2$; and D3, GRAPPA $2\times2$ with DL reconstruction. Each parameter uses a common color scale across the three datasets.}
\label{fig:parameter_maps}
\end{figure}

Figure~\ref{fig:parameter_maps} shows representative maps of MWF, IEWF, QFWF and $T_2^{\mathrm{IE}}$ obtained with ARUMBA after local PCA denoising. The maps of IEWF and $T_2^{\mathrm{IE}}$ exhibit anatomical contrast across the brain, while the largest QFWF values are predominantly located in regions containing cerebrospinal fluid. These patterns are discernible with all three acquisition and reconstruction strategies. The MWF maps show more pronounced local fluctuations with the conventionally reconstructed $2\times2$ acquisition (D2), whereas the corresponding maps with DL reconstruction (D3) retain clearer white matter contrast, resembling more those obtained with the less accelerated acquisition (D1).

\subsection{MWF maps and regional values}

\begin{figure}[!htbp]
\singlespacing
\centering
\includegraphics[width=0.5\textwidth]{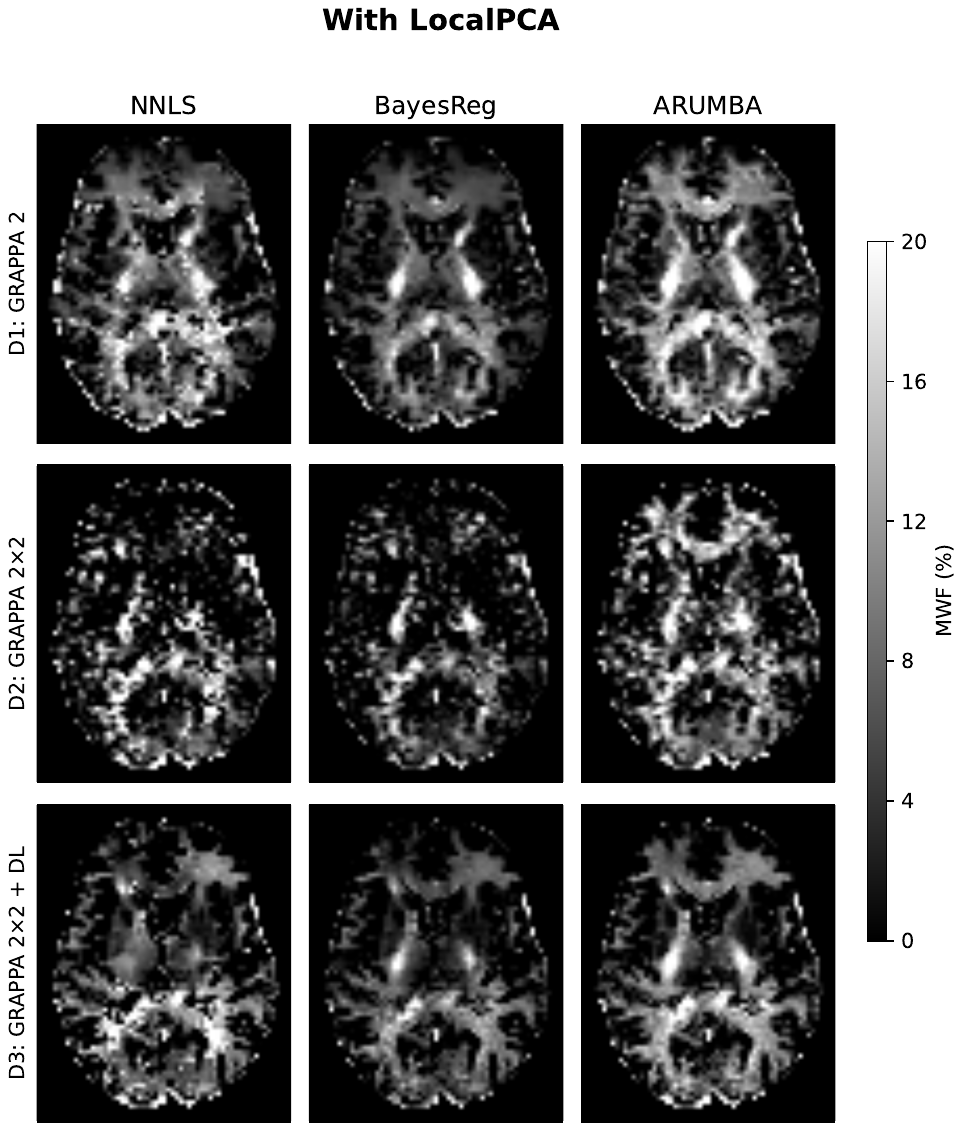}
\caption{Representative axial MWF maps obtained after local PCA denoising. Rows correspond to D1, D2 and D3; columns correspond to NNLS, BayesReg and ARUMBA. All maps share the same grayscale range (0--20\%).}
\label{fig:maps}
\end{figure}

Figure~\ref{fig:maps} compares the MWF maps obtained with the three spectral estimators after local PCA denoising. For each estimator, the D1 and D3 maps delineate major WM structures more clearly than the D2 maps. The conventionally reconstructed $2\times2$ data show a granular pattern, with areas of near-zero MWF, particularly in the frontal lobes, interspersed with areas of high MWF. This pattern is less pronounced with ARUMBA than with NNLS or BayesReg. The D3 maps show markedly fewer such local fluctuations, although MWF appears lower in some regions relative to D1. BayesReg generally yields lower MWF values than the other estimators. Although local PCA reduces the granular appearance of the maps, considerable local fluctuations remain in D2.

\begin{figure}[!htbp]
\singlespacing
\centering
\includegraphics[width=\linewidth]{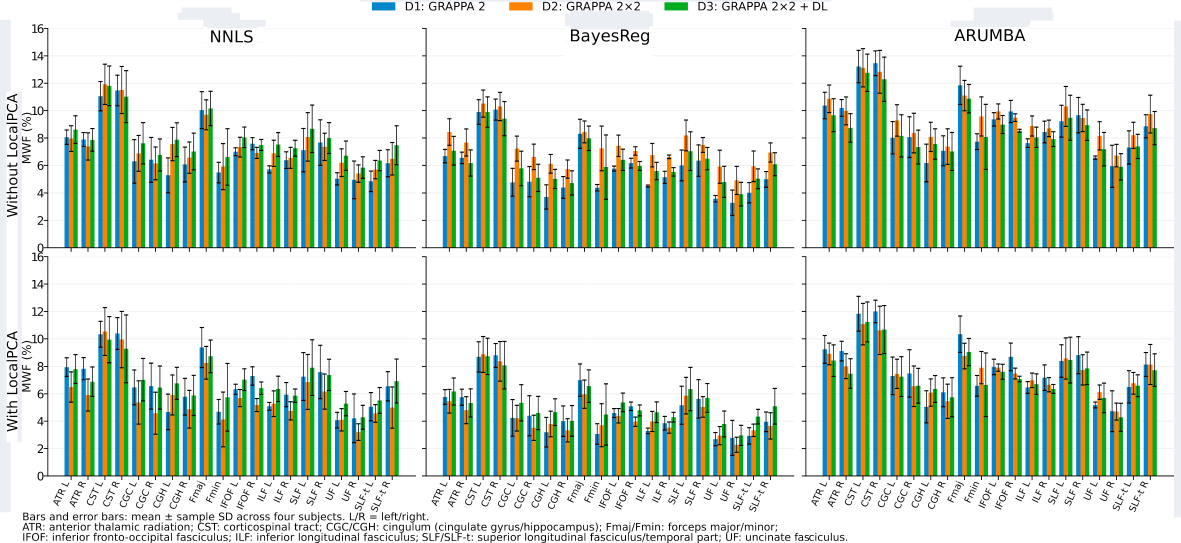}
\caption{Mean MWF across subjects in the 20 white matter tracts of the JHU-ICBM white-matter tractography atlas. Columns show NNLS, BayesReg and ARUMBA, and rows show results without and with local PCA. Bars represent D1, D2 and D3; error bars indicate the sample SD across the four subjects. L and R denote the left and right hemispheres. Tract abbreviations are defined in the figure.}
\label{fig:tract_mwf}
\end{figure}

Figure~\ref{fig:tract_mwf} shows the mean MWF of the 20 WM tracts across subjects. Despite differences in the absolute MWF values, all three estimators reproduced a similar regional pattern across datasets, including relatively high values in the corticospinal tracts and forceps major and lower values in the uncinate fasciculi. ARUMBA generally yielded the highest MWF values, followed by NNLS and BayesReg. Averaged across tracts, the MWF of the denoised D1 data was $6.67\pm0.65$\%, $4.74\pm0.51$\% and $7.85\pm0.78$\% for NNLS, BayesReg and ARUMBA, respectively (mean $\pm$ SD across subjects). Local PCA reduced the mean MWF for every dataset and estimator. The largest reductions were generally observed for D2; for example, BayesReg MWF decreased from 7.27\% to 4.55\% after denoising D2, compared with a decrease from 5.67\% to 4.74\% for D1.

\subsection{\texorpdfstring{$T_2$}{T2} spectra and cutoff sensitivity}

\begin{figure}[!htbp]
\singlespacing
\centering
\includegraphics[width=\linewidth]{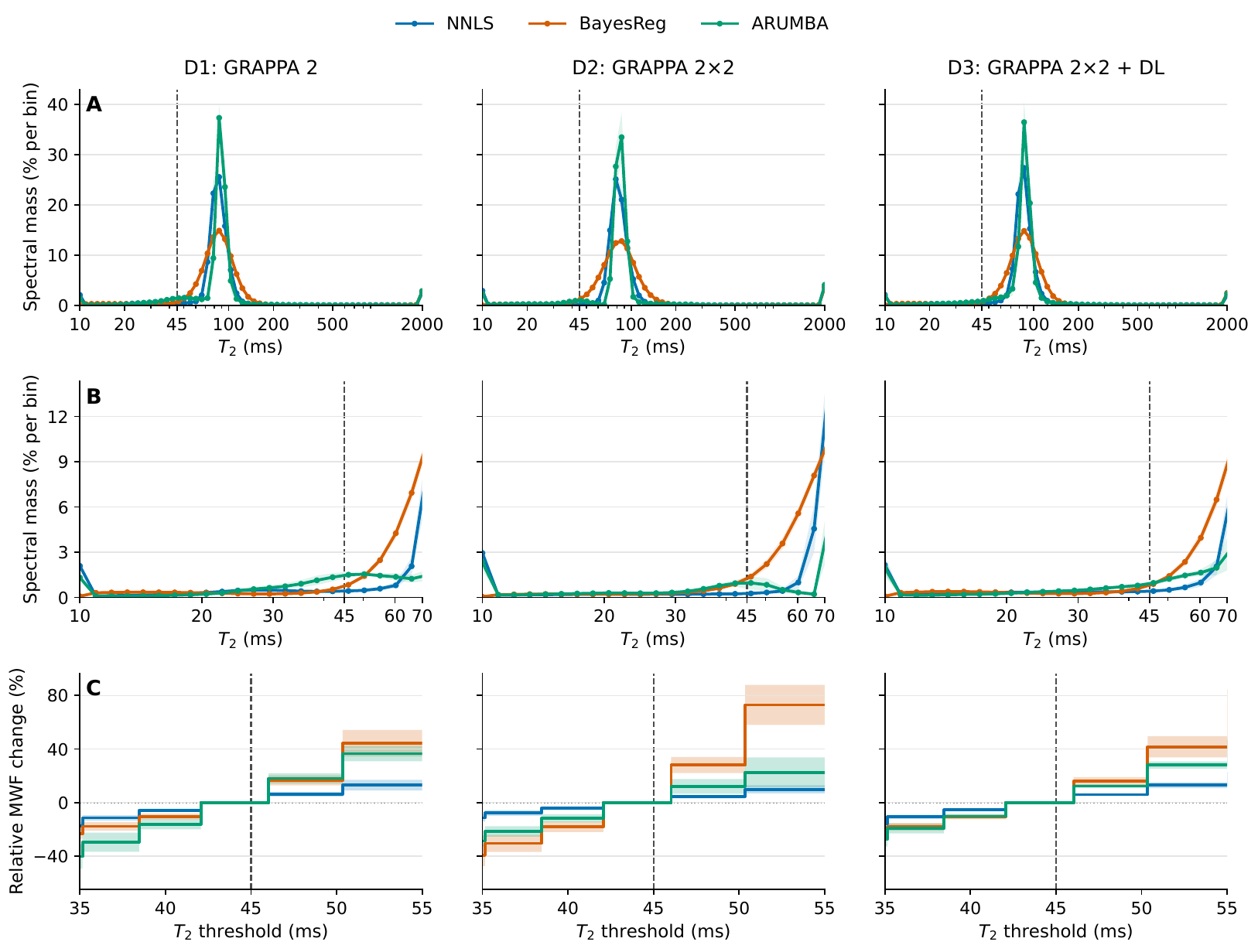}
\caption{Mean $T_2$ spectra across voxels and subjects and sensitivity to the short-$T_2$ cutoff in the tract-based WM masks after local PCA denoising. Columns correspond to D1, D2 and D3. (A) Mean normalized spectra across the full $T_2$ grid. (B) Magnification of the short-$T_2$ region. Spectral amplitudes represent the percentage of total signal assigned to each discrete bin. (C) Relative change in MWF as the cutoff varies between 35 and 55 ms, relative to 45 ms. Curves and shaded areas represent the mean and $\pm1$ SD across the four subjects. Vertical dashed lines indicate the 45 ms cutoff.}
\label{fig:spectra}
\end{figure}

Figure~\ref{fig:spectra} shows the mean WM spectra and the relative variation of MWF with the myelin-water $T_2$ cutoff for the denoised datasets. NNLS yielded the most distinct separation between the short- and intermediate-$T_2$ lobes in the mean spectra. The ARUMBA spectra exhibited broader short-$T_2$ lobes, with spectral weights extending into the transition region. BayesReg yielded smoother distributions, with a less distinct valley between the two lobes. Averaging spectra across voxels and subjects can broaden the voxelwise lobes when their positions vary spatially or between subjects. The differences in spectral shape were accompanied by different sensitivities to the cutoff.

For NNLS, increasing the cutoff from 45 to 50 ms resulted in a relative increase in MWF of 4.4--6.2\% across the three denoised datasets, with respect to the MWF at 45 ms. The corresponding relative increases were 12.1--18.1\% for ARUMBA and 16.0--28.0\% for BayesReg. When the cutoff was increased to 55 ms, the relative increases were 9.9--13.0\%, 22.6--36.6\% and 41.6--72.9\%, respectively. Thus, NNLS showed the lowest sensitivity to the cutoff; BayesReg showed the largest increase when the cutoff approached the intermediate-$T_2$ contribution. ARUMBA exhibited an intermediate behavior at 55 ms. For BayesReg, D2 was particularly sensitive to the cutoff: increasing it from 45 to 55 ms increased MWF by 72.9\% relative to its value at 45 ms, compared with 41.6\% for D3.

\subsection{Regional agreement}

\begin{figure}[!htbp]
\singlespacing
\centering
\includegraphics[width=\linewidth]{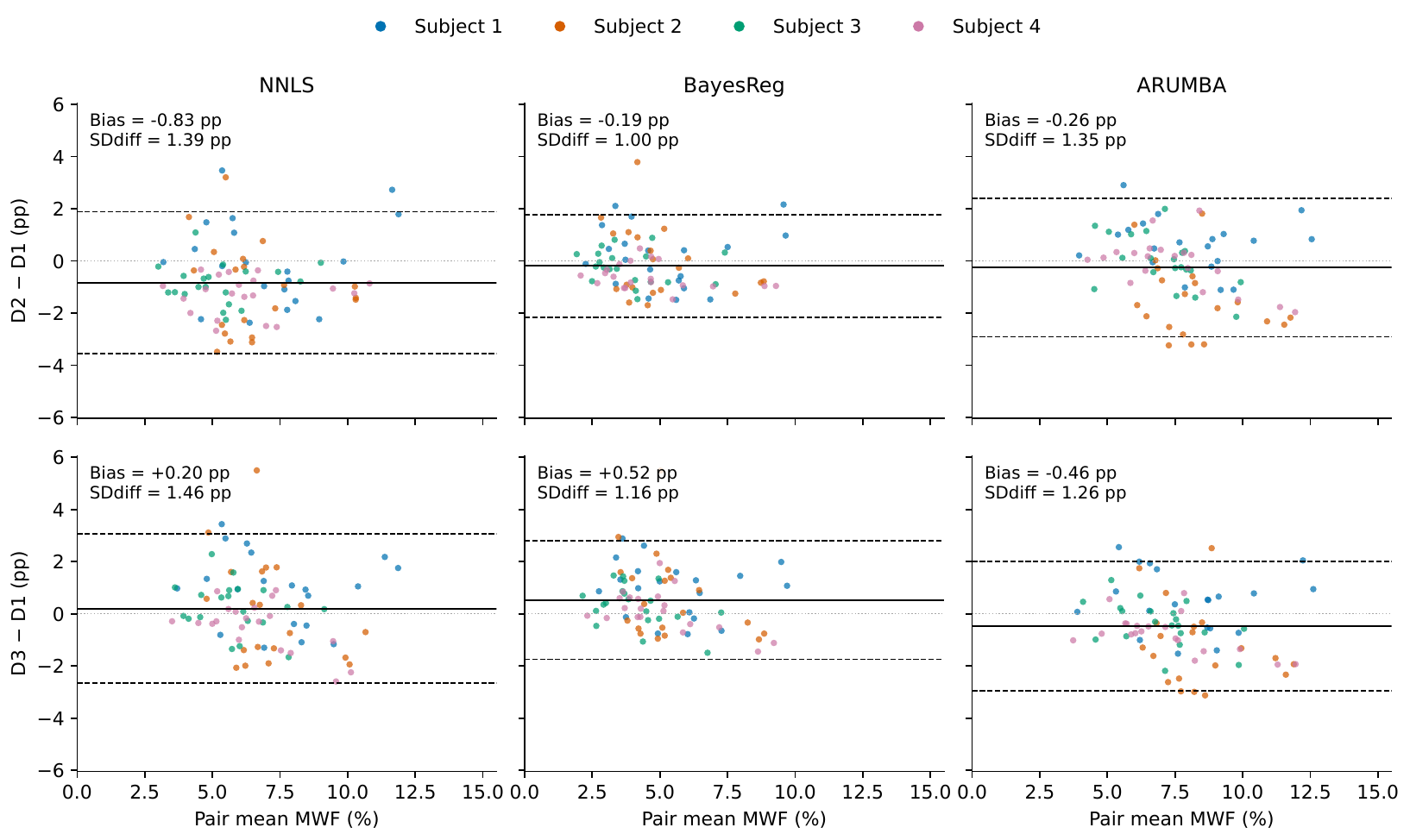}
\caption{Bland--Altman plots of tract-averaged MWF for the denoised datasets. The upper and lower rows compare D2 and D3, respectively, against D1. Each point represents a WM tract from one subject (20 tracts per subject). Colors indicate subjects. Horizontal lines represent the pooled mean difference and descriptive limits of agreement (mean difference $\pm1.96$ SD). The SD in the plots is calculated across all 80 tract differences, whereas Table~\ref{tab:agreement} reports the mean of the four subject-specific SDs. MWF differences are absolute differences on the percentage scale (pp).}
\label{fig:ba}
\end{figure}

Figure~\ref{fig:ba} shows the Bland--Altman plots for the comparisons of D2 and D3 with D1 after local PCA denoising. The largest negative bias relative to D1 was observed for NNLS with D2 ($-0.83$\%), whereas the largest positive bias was observed for BayesReg with D3 ($+0.52$\%). BayesReg with D2 had the smallest absolute bias ($-0.19$\%). Table~\ref{tab:agreement} summarizes the regional agreement metrics for each estimator and matched denoising condition.

\begin{table}[!htbp]
\centering\small\singlespacing
\caption{Agreement of tract-averaged MWF between the reference acquisition D1 and the more accelerated acquisition reconstructed conventionally (D2) or with DL (D3). Bias is the signed difference (D2 or D3 minus D1); SD of diff. is the SD of regional differences. Bias, SD of diff. and RMSE are expressed as absolute differences in MWF percentage points (\%). RMSE and Pearson $r$ are calculated across tract means, and slope refers to the regression of D2 or D3 on D1 tract means. Values are mean $\pm$ SD across subjects.}
\label{tab:agreement}
\resizebox{\linewidth}{!}{\begin{tabular}{llllllll}
\toprule
Comparison & LocalPCA & Method & Bias (\%) & SD of diff. (\%) & RMSE (\%) & Slope & Pearson $r$ \\
\midrule
D1 vs D2 & No & NNLS & 0.40 \(\pm\) 0.44 & 1.08 \(\pm\) 0.42 & 1.17 \(\pm\) 0.48 & 0.78 \(\pm\) 0.10 & 0.846 \(\pm\) 0.086 \\
D1 vs D2 & No & BayesReg & 1.61 \(\pm\) 0.34 & 0.94 \(\pm\) 0.36 & 1.86 \(\pm\) 0.44 & 0.66 \(\pm\) 0.15 & 0.870 \(\pm\) 0.131 \\
D1 vs D2 & No & ARUMBA & 0.55 \(\pm\) 0.53 & 1.08 \(\pm\) 0.30 & 1.27 \(\pm\) 0.32 & 0.69 \(\pm\) 0.11 & 0.863 \(\pm\) 0.105 \\
D1 vs D3 & No & NNLS & 0.91 \(\pm\) 0.43 & 1.18 \(\pm\) 0.38 & 1.48 \(\pm\) 0.51 & 0.68 \(\pm\) 0.10 & 0.813 \(\pm\) 0.106 \\
D1 vs D3 & No & BayesReg & 0.52 \(\pm\) 0.32 & 0.90 \(\pm\) 0.39 & 1.04 \(\pm\) 0.45 & 0.72 \(\pm\) 0.13 & 0.874 \(\pm\) 0.127 \\
D1 vs D3 & No & ARUMBA & -0.28 \(\pm\) 0.58 & 1.06 \(\pm\) 0.40 & 1.18 \(\pm\) 0.38 & 0.73 \(\pm\) 0.12 & 0.861 \(\pm\) 0.118 \\
D1 vs D2 & Yes & NNLS & -0.83 \(\pm\) 0.54 & 1.24 \(\pm\) 0.56 & 1.58 \(\pm\) 0.36 & 0.81 \(\pm\) 0.17 & 0.805 \(\pm\) 0.135 \\
D1 vs D2 & Yes & BayesReg & -0.19 \(\pm\) 0.31 & 0.92 \(\pm\) 0.41 & 0.98 \(\pm\) 0.31 & 0.80 \(\pm\) 0.14 & 0.867 \(\pm\) 0.098 \\
D1 vs D2 & Yes & ARUMBA & -0.26 \(\pm\) 0.88 & 1.12 \(\pm\) 0.21 & 1.30 \(\pm\) 0.50 & 0.68 \(\pm\) 0.13 & 0.840 \(\pm\) 0.093 \\
D1 vs D3 & Yes & NNLS & 0.20 \(\pm\) 0.57 & 1.33 \(\pm\) 0.50 & 1.41 \(\pm\) 0.48 & 0.60 \(\pm\) 0.19 & 0.741 \(\pm\) 0.199 \\
D1 vs D3 & Yes & BayesReg & 0.52 \(\pm\) 0.37 & 1.08 \(\pm\) 0.40 & 1.20 \(\pm\) 0.47 & 0.67 \(\pm\) 0.15 & 0.813 \(\pm\) 0.144 \\
D1 vs D3 & Yes & ARUMBA & -0.46 \(\pm\) 0.71 & 1.08 \(\pm\) 0.37 & 1.28 \(\pm\) 0.45 & 0.72 \(\pm\) 0.13 & 0.846 \(\pm\) 0.126 \\
\bottomrule
\end{tabular}
}
\end{table}

Table~\ref{tab:agreement} shows that, without denoising, the regional bias of D3 relative to D1 was smaller in magnitude than that of D2 for BayesReg ($+0.52$\% vs. $+1.61$\%) and ARUMBA ($-0.28$\% vs. $+0.55$\%), but larger for NNLS ($+0.91$\% vs. $+0.40$\%). After denoising, the mean $\mathrm{RMSE}_{\mathrm{ROI}}$ relative to D1 was similar for D2 and D3. The respective mean $\mathrm{RMSE}_{\mathrm{ROI}}$ values were 1.58\% and 1.41\% with NNLS, 0.98\% and 1.20\% with BayesReg, and 1.30\% and 1.28\% with ARUMBA. BayesReg provided the lowest mean $\mathrm{RMSE}_{\mathrm{ROI}}$ for both accelerated datasets after denoising. Regional Pearson correlations decreased after local PCA for all three estimators in both D1--D2 and D1--D3 comparisons (Table~\ref{tab:agreement}). With denoising, BayesReg showed the highest regional correlation for D1--D2 ($r=0.867$), whereas ARUMBA showed the highest for D1--D3 ($r=0.846$). Despite their relatively poor spatial appearance, the conventionally reconstructed D2 maps retained substantial correspondence with D1 when averaged within tracts.

\subsection{Voxelwise agreement}

\begin{figure}[!htbp]
\singlespacing
\centering
\includegraphics[width=\linewidth]{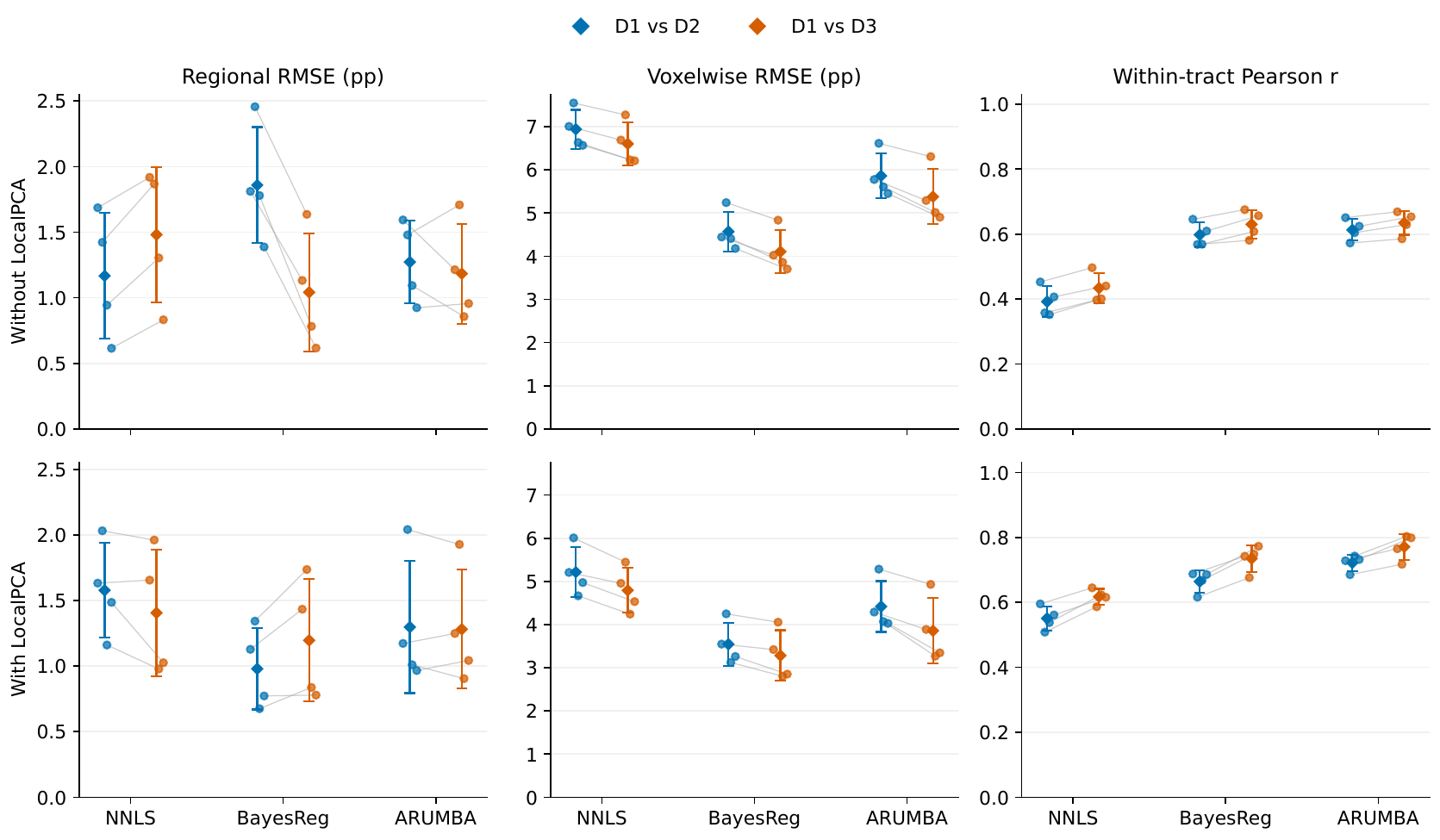}
\caption{Regional and voxelwise agreement with D1. Columns show $\mathrm{RMSE}_{\mathrm{ROI}}$, $\mathrm{RMSE}_{\mathrm{vox}}$ and mean within-tract Pearson correlation; RMSE is expressed on the percentage scale of MWF (pp). Rows show results without and with local PCA denoising. Points represent individual subjects, with paired observations connected by lines; markers and error bars show the mean and SD across subjects. Within each row, D1, D2 and D3 are processed with the same denoising strategy.}
\label{fig:agreement}
\end{figure}

Figure~\ref{fig:agreement} presents the mean $\mathrm{RMSE}_{\mathrm{vox}}$ and mean within-tract Pearson correlation alongside the mean $\mathrm{RMSE}_{\mathrm{ROI}}$ described above. The voxelwise metrics revealed more consistent differences between D2 and D3 than the regional metrics. For all three estimators, D3 exhibited lower mean $\mathrm{RMSE}_{\mathrm{vox}}$ and higher within-tract correlation with D1 than D2, both with and without local PCA denoising. For the denoised datasets, the mean $\mathrm{RMSE}_{\mathrm{vox}}$ relative to D1 was 5.21\% for D2 and 4.79\% for D3 with NNLS, 3.55\% and 3.28\% with BayesReg, and 4.42\% and 3.86\% with ARUMBA. The corresponding correlations with D1 were 0.55 and 0.62, 0.66 and 0.74, and 0.72 and 0.77, respectively. BayesReg yielded the lowest absolute voxelwise differences, while ARUMBA yielded the highest local correlations in the denoised datasets.

Local PCA improved both voxelwise metrics relative to D1 in all six comparisons (two accelerated datasets and three estimators): mean $\mathrm{RMSE}_{\mathrm{vox}}$ decreased and within-tract correlation increased. In contrast, mean $\mathrm{RMSE}_{\mathrm{ROI}}$ decreased in only two of the six comparisons and increased in the other four, while regional correlation decreased in all six (Table~\ref{tab:agreement}). For instance, for BayesReg the mean $\mathrm{RMSE}_{\mathrm{ROI}}$ between D1 and D2 decreased from 1.86\% without denoising to 0.98\% with denoising, while the corresponding mean $\mathrm{RMSE}_{\mathrm{ROI}}$ for NNLS increased from 1.17\% to 1.58\%. The direct comparison of D2 and D3 also showed substantial local differences despite identical acquired data: after denoising, the mean $\mathrm{RMSE}_{\mathrm{vox}}$ was 4.26\%, 2.69\% and 3.01\% for NNLS, BayesReg and ARUMBA, respectively.
\FloatBarrier

\section{Discussion}
This proof-of-concept study supports the feasibility of spin-echo-based myelin water imaging at 0.55 T using a 3D multi-echo GRASE sequence. Anatomically informative MWF maps were obtained from the conventional parallel imaging acquisition in approximately 13 min. A more highly accelerated acquisition reduced the scan time by half, with a substantial degradation of spatial map quality when reconstructed conventionally. DL reconstruction partly compensated for this loss, improving local agreement with the less accelerated acquisition. The magnitude of these effects depended on both the denoising and spectral estimation strategies.

\subsection{Feasibility of MWI at low field}
Our findings complement previous work demonstrating the feasibility of MWI at 0.55 T using multi-gradient-echo data \citep{Schaeper2024}. Reduced susceptibility-related effects at low field may favor the decomposition of gradient-echo signals, whereas the GRASE approach investigated here estimates the distribution of $T_2$ relaxation times from a train of refocused echoes. The present results extend the range of available low-field MWI techniques to refocused-echo relaxometry, a widely used approach to myelin water quantification at higher field strengths. In addition to MWF, the illustrative maps in Figure~\ref{fig:parameter_maps} show spatial contrast in the intra- and extracellular water fraction, quasi-free water fraction and intermediate-component $T_2$. These parameters offer complementary descriptions of the relaxation spectrum; their quantitative agreement and validity were not evaluated in this study.

A relevant feature of the present study is that useful spatial contrast was obtained with a conventional GRAPPA $\times2$ acquisition. At 2.5 mm isotropic resolution, a scan time of 13:17 min may be acceptable for research protocols or targeted quantitative investigations at 0.55 T. The approximately 6.5-min alternative is attractive when examination time or patient tolerance is a priority. Based on the present results, we would favor D1 with local PCA denoising when acquisition time permits, and D3 with local PCA when a shorter examination is required. ARUMBA and BayesReg provide complementary trade-offs between local correlation and absolute differences, without establishing which yields more accurate MWF.

\subsection{Acquisition acceleration and image reconstruction}

Parallel imaging acceleration reduces SNR through reduced sampling and spatially varying noise amplification that depends on the undersampling pattern and coil sensitivities \citep{Griswold2002,Robson2008}. Acceleration factors of two have been commonly used in published parallel imaging studies at 0.55 T \citep{Ayde2025}. The increase from GRAPPA $\times2$ to $2\times2$ substantially reduced the acquisition time but made the estimation of small spectral contributions more difficult. DL reconstruction improved voxelwise agreement of MWF estimates with the less accelerated acquisition. Recent work on accelerated 3D-GRASE has also highlighted the difficulty of preserving MWF when exploiting redundancy across echoes during reconstruction \citep{Byanju2025}. The network used for D3 had been trained on 3D data acquired at 1.5 and 3 T; further training tailored to multi-echo relaxometry at low field could improve the preservation of the decay curves and their derived quantitative parameters, but was beyond the scope of this study.

An important distinction emerged between regional and voxelwise agreement. Conventionally reconstructed D2 maps often exhibited regional differences comparable to those of D3, despite visibly larger local fluctuations. This is expected when positive and negative voxelwise differences partially compensate during spatial averaging. As illustrated by Eq.~\eqref{eq:decomposition}, the regional metric does not directly account for the within-tract dispersion of voxelwise differences. This distinction helps explain why DL produced a consistent improvement in voxelwise agreement but a less consistent improvement in regional RMSE. The choice of an evaluation metric should therefore reflect the intended spatial scale of the investigation. Regional averages may be sufficient for certain tract-level studies, whereas applications involving localized white matter abnormalities require greater emphasis on spatial fidelity.

\subsection{Denoising and spectral estimation}

Local PCA denoising generally improved the anatomical appearance of the MWF maps and the voxelwise agreement between acquisitions. Its effect on regional estimates was more complex: mean MWF decreased for all estimators and datasets, regional correlation with D1 decreased in every comparison, and regional RMSE improved in only two of six comparisons. The contrasting behavior of local and regional metrics indicates that improved spatial correspondence within tracts need not preserve the differences in mean MWF between tracts. The granular appearance of the conventionally reconstructed accelerated maps may reflect local over- and underestimation of MWF induced by noise, including spatially correlated noise introduced by parallel imaging. The relatively large reductions in the D2 data suggest that the effects of noise and its suppression become more pronounced at higher acceleration. The observed shifts in MWF also indicate that denoising and spectral estimation are coupled processing steps. In a multicomponent inverse problem, a change in the measured echo train can alter both the estimated distribution of spectral weights and their integral over a particular relaxation-time interval. Previous work has shown that the choice of regularization affects the estimated $T_2$ distribution and the stability of its derived parameters \citep{CanalesComparison2021,CanalesBayes2021,Fischi2022}. These considerations are particularly relevant when comparing MWF measurements obtained with different processing pipelines.

The three estimators investigated here illustrate different trade-offs. NNLS yielded the most distinct separation between the short- and intermediate-$T_2$ lobes of the mean spectra and the smallest variation in MWF when the cutoff was changed. This behavior is consistent with the sparse spectra typically returned by the active-set NNLS solver: when relaxation components are resolved, their spectral weights tend to be concentrated in a few bins. A low spectral amplitude near the cutoff then limits the change in MWF as the cutoff varies. However, the small myelin-water contribution may not be detected under noisy conditions \citep{CanalesComparison2021}, so low cutoff sensitivity does not necessarily indicate accurate spectral estimation. BayesReg exhibited lower absolute voxelwise differences but greater cutoff sensitivity, consistent with the broader spectral distributions induced by its regularization. ARUMBA exhibited relatively high spatial correlations between acquisitions and retained more distinct short-$T_2$ contributions than BayesReg.

We fixed the common myelin-water $T_2$ cutoff at 45 ms across estimators and datasets, as this value lies in the transition region between the short- and intermediate-$T_2$ contributions in the mean spectra. The sensitivity analysis illustrates how the definition of MWF interacts with the properties of the estimator, highlighting the importance of using a consistent cutoff when comparing measurements across acquisition and processing strategies.

\subsection{Limitations and future directions}

This proof-of-concept study included four healthy volunteers scanned at a single field strength and on one scanner. The comparisons characterize agreement between acquisition and processing strategies in this setting. Validation of MWF accuracy and sensitivity to pathology will require larger cohorts, matched acquisitions at different field strengths and, where possible, independent reference measurements. Repeated acquisitions with identical parameters would additionally allow estimation of test--retest variability. The relatively large native voxel size may increase partial volume effects, particularly near tissue boundaries and in smaller tracts. Furthermore, the spatial normalization and interpolation used for the voxelwise analysis can influence the absolute values of local agreement metrics. The native-space spectral analysis avoided this interpolation, while retaining the anatomical correspondence provided by the tract atlas.

We evaluated DL reconstruction for the more highly accelerated acquisition to assess whether it could compensate for the loss of map quality associated with increased acceleration, using conventional GRAPPA at the lower acceleration as a practical standard reference. Consequently, the effect of DL at the lower acceleration and its interaction with acceleration were not assessed. Likewise, the denoising analysis was restricted to one local PCA configuration, and the spectral estimators were selected to represent three different approaches to the inverse problem.

\section{Conclusion}
This proof-of-concept study supports the feasibility of myelin water imaging using 3D multi-echo GRASE at 0.55 T with conventional parallel imaging and local PCA denoising in approximately 13 min at 2.5 mm isotropic resolution. When shorter acquisition times are required, DL reconstruction of the more highly accelerated data provides an alternative in less than 7 min, with improved voxelwise agreement relative to conventional reconstruction at the same acceleration. Regional averages alone were less sensitive to degradation of local map quality. Local PCA consistently improved voxelwise agreement but not regional agreement, while the spectral estimators differed in their spatial correspondence, absolute MWF values and sensitivity to the myelin-water $T_2$ cutoff. These findings favor the less accelerated acquisition when time permits and highlight the importance of evaluating spatial map quality alongside regional averages when selecting faster protocols.

\section*{Declaration of the use of AI}

The authors used ChatGPT (GPT-6.2) to check grammar and improve clarity and readability of the manuscript. ChatGPT also assisted in developing scripts for spatial normalization, quantitative analysis, and figure generation. Figures were produced from MRI-derived data using plotting scripts; no generative image synthesis was used. The authors are responsible for reviewing the scripts, verifying the scientific content, and approving the final manuscript. The DL-based MRI reconstruction used in this study is described in Methods.

\section*{Data Availability Statement}

The multicomponent $T_2$ reconstruction toolbox is publicly available at \url{https://github.com/ejcanalesr/multicomponent-T2-toolbox}. The human MRI data are not publicly available due to ethical and privacy restrictions. Access requests may be considered subject to the applicable consent conditions and institutional approvals.

\section*{Author Contributions}

E.J.C.-R.: Conceptualization, Supervision, Investigation, Methodology, Project administration, Data curation, Formal analysis, Software, Validation, Visualization, Writing -- original draft, Writing -- review \& editing.
T.Y.: Investigation, Data acquisition, Data curation, Validation, Software, Writing -- review \& editing.
J.P.: Investigation, Data curation, Writing -- review \& editing.
D.N.: Investigation, Data curation, Writing -- review \& editing.
J.M.G.: Investigation, Writing -- review \& editing.
T.K.: Investigation, Resources, Data curation, Writing -- review \& editing.
T.H.: Investigation, Data acquisition, Resources, Data curation, Writing -- review \& editing.
G.F.P.: Conceptualization, Supervision, Investigation, Methodology, Project administration, Data acquisition, Data curation, Resources, Writing -- review \& editing.

\section*{Funding}

E.J.C.-R. acknowledges support from the Ram\'{o}n y Cajal fellowship RYC2023-042763-I, funded by the Spanish Ministry of Science, Innovation and Universities and the Spanish State Research Agency (MICIU/AEI/10.13039/501100011033), and co-funded by the European Social Fund Plus (ESF+).

\section*{Conflict of Interest Statement}

G.F.P., T.H., J.P., and T.Y. are employees of Siemens Healthineers International AG, Switzerland. T.K. and D.N. are employees of Siemens Healthineers AG, Germany.

\FloatBarrier
\bibliographystyle{plainnat}
\bibliography{references}

\end{document}